\documentclass[aps,pre,reprint,superscriptaddress,nofootinbib,amsmath,amssymb,showkeys,longbibliography]{revtex4-2}

\usepackage{iftex}
\ifPDFTeX
  \usepackage[T1]{fontenc}
  \usepackage[utf8]{inputenc}
\fi
\usepackage{graphicx,booktabs}
\usepackage{tikz}
\usepackage[expansion=false, nopatch=footnote]{microtype}
\IfFileExists{xurl.sty}{\usepackage{xurl}}{\usepackage{url}}
\usepackage{xcolor}
\usepackage[unicode,colorlinks=true,citecolor=blue,linkcolor=blue,urlcolor=blue]{hyperref}
\hypersetup{
  pdftitle={Too Clean to Switch: An Econophysics Approach to Carbon Leakage},
  pdfauthor={Bastian Castorene and Matías Cáceres Habit},
  pdfsubject={Working paper on electricity trade and domestic fuel switching},
  pdfkeywords={carbon leakage, relative entropy, electricity trade, marginal emissions}
}

\usepackage{orcidlink}

\begin{document}
\makeatletter
\let\OriginalAuthorMark\frontmatter@thefootnote
\renewcommand{\frontmatter@thefootnote}{%
  \ifnum\csname c@\@mpfn\endcsname=2\relax
    \ensuremath{\therefore}%
  \else
    \OriginalAuthorMark
  \fi}
\makeatother

\title{Too Clean to Switch: An Econophysics Approach to Carbon Leakage} 
\author{Bastian Castorene,\orcidlink{0009-0002-9075-5716}}
\email{bastian.castorene@gmail.com}
\affiliation{Instituto de Física, Pontificia Universidad Católica de Valparaíso, Casilla 4950, 2373223 Valparaíso, Chile}
\affiliation{Departamento de Física, Universidad Técnica Federico Santa María, 2390123 Valparaíso, Chile}
\author{Matías Cáceres Habit,\orcidlink{0009-0004-2141-8729}}
\email{mcaceresh@fen.uchile.cl}
\affiliation{School of Economics and Business, Universidad de Chile, Diagonal Paraguay 257, Santiago, Chile}
\date{December 19, 2026}
\begin{abstract}
A carbon charge on domestic electricity can cut emissions at home through fuel switching or displace them abroad through additional imports. We model both responses as reallocations of supply shares whose cost is measured by relative entropy. The result is a fluctuation-response relation: the fuel-switching response is proportional to the variance of emission rates among sources operating in the same interval, and the charge reduces joint domestic and foreign emissions only if the ratio of domestic to trade response scales exceeds a critical value. Both responses derive from a nested free energy whose susceptibility matrix obeys a Maxwell relation, so that leakage is the sign of an off-diagonal susceptibility. Consequently, only the differential part of carbon prices can cause leakage, and a border adjustment removes it only if it charges marginal rather than average emissions. Pooling intervals inflates the variance, whereas pooling technologies suppresses it, and fixing individual interconnectors yields sharp bounds on the critical ratio. We apply the framework to Britain's Carbon Price Support using 140,256 half hours from 2012 to 2019. For April 2015 through December 2019, with both import routes free, the critical ratio is 0.585 when all gas is treated as combined cycle and 1.389 when it is treated as open cycle. The framework thus connects observable fluctuations within each interval to the sign of carbon leakage and makes explicit which assumptions about technological flexibility and interconnection determine it.
\end{abstract}
\maketitle

\makeatletter
\let\frontmatter@thefootnote\OriginalAuthorMark
\makeatother

\section{Introduction}
A domestic power system facing a carbon charge can reduce its emissions in two ways: by switching from coal to cleaner domestic fuels or by importing more electricity. The two channels differ in one essential respect. Fuel switching lowers emissions at home, whereas additional imports require a trading partner to supply more power, holding exports and demand fixed, and the emissions caused abroad by that supply may offset part of the domestic reduction. This raises a simple quantitative question: how much domestic substitution is needed to offset the emissions associated with the trade response?

The literature on carbon leakage has long emphasized trade exposure and market structure \cite{r1,r2,r3}, and recent evidence places electricity at the center of the problem. A systematic review and meta-analysis of emissions trading systems identifies cross-regional electricity trade as the main source of leakage in California's program and in the Regional Greenhouse Gas Initiative, and calls for further evidence on the role of international electricity trade \cite{chen2026}. In California itself, roughly half of the reported reduction in emissions from electricity imports could be construed as leakage \cite{bushnell2026}. Electricity also differs from other traded goods in a way that matters for measurement: substitution is constrained by the units running at each moment. When all coal units are idle, gas cannot displace coal in that hour. Annual fuel totals conceal this constraint, which motivates an analysis at the resolution of the settlement interval.

Our connection to statistical physics lies in the response of a probability distribution to a change in incentives. The relevant analogy is neither thermodynamic entropy \cite{r4}, which imposes no equal and opposite movement of emissions across economies, nor Shannon entropy \cite{r5} as a measure of uncertainty about a source. Entropy-based measures have nonetheless proved informative in spatial systems \cite{r6,r7}, throughout econophysics \cite{r8,r9,bormashenko2026} and in climate-related finance, where they summarize how shocks are shared among carbon-intensive firms \cite{lee2026}. In electricity, the entropy of national generation mixes is used to track their diversification \cite{kaczmarek2026}. Such an index, however, describes the composition of a mix, not how that mix responds to a price. We therefore ask a different question: which fluctuations in a distribution of technologies predict an emissions response?

We answer it locally, through a fluctuation-response relation of the kind familiar from statistical mechanics, in which the covariance between an observable and a conjugate variable sets the response to a change in a parameter \cite{r24,tamburrini2026}. We consider an increase in the charge at an observed operating point and take as our unit of analysis the source of a megawatt-hour within a given interval. The relevant fluctuations are therefore those across sources operating at the same time. A change in the variance of emissions across months is a different object: as in other aggregated systems \cite{pinheiro2026}, pooling discards information, and we show below that in electricity it biases the inferred response.

Relative entropy \cite{r10,r11} provides the bridge between fluctuations and response. In statistical mechanics, reweighting a reference distribution can be cast as a relative-entropy variational problem that recovers the canonical and microcanonical ensembles and separates restrictions of support from redistribution within it \cite{romano2026}, a distinction that will matter for the set of active generators. In economics, the same variational structure underlies models of discrete choice \cite{r12}. We use relative entropy in two roles. It represents the cost of changing supply shares, and, as in entropic stress testing and divergence-based measures of systemic risk \cite{r13,r14,pamukov2026}, it measures the smallest change in the origins of additional imports that would reverse a prediction.

We apply this framework to Britain's Carbon Price Support (CPS), a unilateral surcharge on the fossil fuels used for power generation. Previous work on its interconnectors \cite{r15,r16}, on domestic fuel switching \cite{r17} and on the marginal emissions of electricity trade \cite{r18} motivates a separation of domestic and foreign responses, which we obtain from the chain rule for relative entropy \cite{r19}. We take the resulting expressions to half-hourly operating data and compare the flows with official statistics \cite{r20,r21,r22}.

Closest in spirit to our question is the work of Murray-Leclair \cite{r23}, which examines how substitution between fuels affects leakage under asymmetric carbon pricing. In Canadian manufacturing, plants switched from oil to gas and output shifted toward cleaner plants within British Columbia, with no significant production shift toward unregulated provinces. That evidence concerns substitution across plants and years. We ask instead how much substitution is possible among generators operating at the same time.

The paper makes four contributions. First, we derive the threshold ratio of domestic to trade response scales at which a marginal increase in the charge reduces joint emissions (Sec.~\ref{sec:model}). Second, we show that both responses derive from a nested free energy, whose susceptibility matrix obeys a Maxwell relation and turns leakage into the sign of an off-diagonal element; as a consequence, only the differential part of carbon prices can cause leakage, and a border adjustment closes it only if it charges marginal emissions (Sec.~\ref{sec:potential}). Third, we quantify how pooling hours or technologies shifts the threshold and how far the origin of marginal imports must move to reverse its sign (Sec.~\ref{sec:aggregation}). Fourth, after describing the British data (Sec.~\ref{sec:data}) and testing the robustness of the sign (Sec.~\ref{sec:robustness}), we bound the threshold when individual import routes cannot adjust (Sec.~\ref{sec:capacity}). Monthly regressions (Sec.~\ref{sec:monthly}) and an interpretation of the annual results (Sec.~\ref{sec:interpretation}) complete the analysis. Throughout, the results map assumptions to testable predictions without inferring a behavioral response from market shares.

\section{Fluctuations and response}\label{sec:model}
We first derive the local response of emissions to the charge within a single interval, in the language of equilibrium statistical mechanics, and then split that response into a domestic and a trade component.

\subsection{Taxable and physical emissions}
\begin{figure}[tbp]
\centering
\begin{tikzpicture}[
    font=\sffamily\small,
    >=stealth
]

\definecolor{dom}{HTML}{006C70}
\definecolor{imp}{HTML}{A54420}

\node[align=center] (draw) at (0,0)
    {\textbf{1 MWh drawn at random from $Q$}\\[3pt]
    Source $i$ with probability $p_i$};

\draw[thick,black!65]
    (draw.south) -- (0,-0.78);

\foreach \x/\col/\name/\prob/\tax/\side in {%
    -2/dom/Domestic generation/1-f/g_i/right,%
     2/imp/Imports/f/0/left%
}{
    \draw[->,thick,\col]
        (0,-0.78) -| (\x,-1.42)
        node[pos=.75,\side] {$\prob$};

    \begin{scope}[shift={(\x,-1.42)}]

        \fill[\col!5]
            (-1.88,0) rectangle (1.88,-2.13);

        \fill[\col]
            (-1.88,0) rectangle (1.88,-.64);

        \node[
            white,
            font=\sffamily\bfseries\small
        ] at (0,-.32) {\name};

        \draw[\col!35]
            (-1.65,-1.36) -- (1.65,-1.36);

        \node[anchor=west]
            at (-1.65,-1) {Physical};

        \node at (.88,-1)
            {$g_i\geq 0$};

        \node[anchor=west]
            at (-1.65,-1.74) {Taxable};

        \node at (.88,-1.74)
            {$d_i=\tax$};

    \end{scope}
}

\end{tikzpicture}
\caption{Emission attributes of one MWh drawn from the supply $Q$ of an interval. The MWh comes from source $i$ with probability $p_i$, from imports with total probability $f$ and from domestic generation with probability $1-f$. Each source has a physical rate $g_i$ and a taxable rate $d_i$, in t~CO$_{2}$/MWh; because the domestic charge exempts imports, $d_i=0$ for them even when $g_i>0$.}
\label{fig:taxable-physical}
\end{figure}
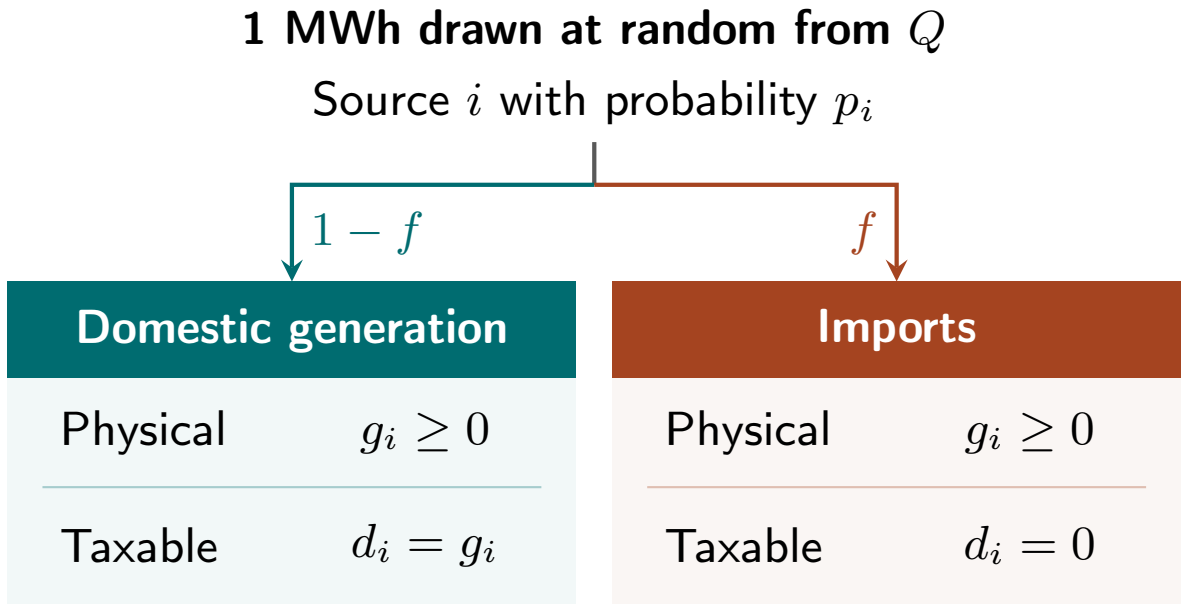

Consider an interval in which a fixed quantity $Q$ is supplied, and draw one MWh from it at random. Source $i$ supplies that MWh with probability $p_{i}$, so the vector $p$ coincides with the supply shares of the interval. Each source carries two emission attributes, both in t CO$_{2}$/MWh: $d_{i}$, the emissions charged by the domestic policy, and $g_{i}$, the physical emissions relevant to this margin. For a domestic generator the two attributes are equal, because the charge applies to the emissions the generator actually produces. For an import they differ: the domestic surcharge does not apply to it, so $d_i=0$, even though its generation abroad may cause positive physical emissions, $g_i>0$. Figure~\ref{fig:taxable-physical} summarizes this distinction.

An increase $h$ in the charge, measured in currency per tonne, changes sourcing. Let $p^{0}$ denote the baseline shares, restricted to sources with positive weight. Holding other costs fixed, we assume that the collective allocation minimizes the following incremental cost per MWh over the probability simplex:
\begin{equation}\label{eq:1}
  \mathcal F(p)=h\sum_i p_i d_i +D(p\Vert p^0)/\beta.
\end{equation}
Here $D(p\Vert p^0)=\sum_i p_i\ln(p_i/p_i^0)$ is the relative entropy, defined in the same way for any pair of distributions, and $\beta>0$ has units of MWh per currency unit, so that a larger $\beta$ makes reallocation less costly. Equation \eqref{eq:1} has the structure of a free energy: the charge $hd_i$ plays the role of an energy, $1/\beta$ that of a temperature, and the relative entropy penalizes departures from the reference allocation. Strict convexity and the adding-up constraint then imply that the unique minimizer is the reweighted distribution
\begin{equation}\label{eq:2}
  p_i(h)=p_i^0\exp(-\beta h d_i)/Z(h),
\end{equation}
where $Z$, the sum of the numerators, acts as a partition function. Equation \eqref{eq:2} is a Gibbs reweighting of $p^0$ of the kind analyzed in Ref. \cite{romano2026}. Denoting derivatives with respect to $h$ by primes and taking expectations and covariances under $p(h)$, differentiation gives $p'_i=-\beta p_i(d_i-\mathbb E[d])$. For any fixed attribute $a$, multiplying by $a_{i}$ and summing yields
\begin{equation}\label{eq:3}
  -\frac{d\mathbb E[a]}{dh}=\beta\operatorname{Cov}(a,d).
\end{equation}
This exponential-family identity \cite{r24} is a fluctuation-response relation, the analog of the fluctuation-dissipation theorem for maximum-entropy models \cite{tamburrini2026}: the response of a mean to the charge equals $\beta$ times its covariance with the conjugate variable $d$. It therefore links fluctuations across MWh within the same interval to a local response. Because imports carry $d_i=0$, $\mathbb E[d]$ measures taxable emissions per MWh of supply, all of which arise at home, and with $a=d$ its response, $\beta\operatorname{Var}(d)$, is never negative. With $a=g$, the response of physical emissions is $\beta\operatorname{Cov}(g,d)$, which may have either sign. What matters, therefore, is the joint distribution of taxable and physical emissions rather than either one alone.

Two qualifications delimit the scope of this result. First, the probability model is conditional on the active set. A source with zero weight cannot enter under Eq. \eqref{eq:2}, so starting a unit, changing its efficiency or expanding capacity would require an additional margin. Second, the calculations below keep $Q$ fixed, thereby excluding changes in final demand and in quantities from omitted sources.

The interior formula also clarifies how constraints enter. Under a common scale and locally fixed linear constraints on shares, the relevant taxable rate is the residual of $d$ after a $p$-weighted projection on the constraint coefficients and a constant. Differentiating the constraints makes this residual orthogonal to them, so the domestic susceptibility becomes $\beta$ times the residual variance. Because a residual variance never exceeds the total variance, constraints can only remove variance from the response, a point to which we return when individual import routes are held fixed in Sec.~\ref{sec:capacity}.

\subsection{Separate adjustment scales}
A single scale $\beta$ treats switching between domestic fuels and switching toward imports as equally costly. It should be clarified, however, that there is no reason to expect this: redispatching domestic plants and changing flows on an interconnector involve different institutions, frictions and contracts. We therefore allow the two decisions to carry different scales.

Let $f$ be the import share and $w$ the conditional domestic shares, and let $\mu$ and $v$ denote the mean and variance of $d$ among domestic sources under $w$. In the notation above, the emission rate of a domestic source is both taxable and physical, $g_i=d_i$, while imports have $d_i=0$ and $g_i=m$, defined below.

Drawing one MWh can then be read as a two-step lottery, as in Fig.~\ref{fig:taxable-physical}. The MWh is first imported, with probability $f$, or produced at home, with probability $1-f$; its source is then drawn within the corresponding group. Writing $\sigma$ for the composition of imports across routes, the shares factorize as $p_i=(1-f)w_i$ for domestic sources and $p_j=f\sigma_j$ for import routes, and the baseline shares factorize in the same way. Substituting these products into the relative entropy separates the two steps. This is the chain rule for relative entropy \cite{r19}:
\begin{equation}\label{eq:chain}
  \begin{split}
  D(p\Vert p^0)&=D_{\mathrm{B}}(f\Vert f^0)+(1-f)\,D(w\Vert w^0)\\
  &\quad+f\,D(\sigma\Vert\sigma^0).
  \end{split}
\end{equation}
Here $D_{\mathrm{B}}(f\Vert f^0)=f\ln(f/f^0)+(1-f)\ln[(1-f)/(1-f^0)]$ is the relative entropy between two Bernoulli distributions. These describe the binary variable that records whether the MWh is imported, under the new and the baseline shares. Each term of Eq. \eqref{eq:chain} therefore prices one decision: $D_{\mathrm{B}}$ the cost of changing how much is imported, $D(w\Vert w^0)$ the cost of reshuffling domestic plants, and $D(\sigma\Vert\sigma^0)$ the cost of changing where imports come from. We hold foreign composition locally fixed, so $\sigma=\sigma^0$ and the last term vanishes. Because imports carry no charge, the charge term of Eq. \eqref{eq:1} reduces to $h(1-f)\mu$. Assigning a scale $\beta_D$ to domestic reallocation and $\beta_F$ to the import decision then gives
\begin{equation}\label{eq:4}
  \mathcal G=(1-f)\left[h\mu+\frac{D(w\Vert w^0)}{\beta_D}\right]+\frac{D_{\mathrm{B}}(f\Vert f^0)}{\beta_F}.
\end{equation}
Both scales are positive, and Eq. \eqref{eq:4} reduces to Eq. \eqref{eq:1} when $\beta_D=\beta_F=\beta$.

Equation \eqref{eq:4} is the incremental cost of supplying one MWh in the interval, and each of its parts has a direct reading. The bracket is the cost of a domestic MWh: the charge paid on the mean domestic intensity $\mu$, plus the cost of moving domestic plants away from their baseline dispatch. It is weighted by $1-f$ because only the domestic fraction of supply pays the charge or requires redispatch. The last term is the cost of moving the import share away from $f^0$, which an interconnector incurs whatever the composition of domestic output. In the language of Eq. \eqref{eq:1}, $\mathcal G$ is the free energy of two coupled subsystems held at different temperatures, $1/\beta_D$ for the domestic composition and $1/\beta_F$ for the import decision. Economically, $\beta_D$ measures the flexibility of domestic dispatch and $\beta_F$ that of trade, and the subsystem with the larger scale responds more strongly to the same charge. A higher charge therefore acts on two margins at once: it cleans the domestic mix at a rate set by $\beta_D$ and shifts supply abroad at a rate set by $\beta_F$. Which effect dominates the change in joint emissions depends on the ratio of the two scales, which Proposition 1 below makes precise.

Because $w$ enters Eq. \eqref{eq:4} only through the bracket, which is multiplied by the positive factor $1-f$, the problem can be solved in two stages.

In the inner stage, minimizing the bracket over $w$ is the single-scale problem of Eq. \eqref{eq:1} restricted to domestic sources. Its solution is the domestic Gibbs distribution $w_i\propto w_i^0\exp(-\beta_D h d_i)$, with partition function $Z_D=\sum_i w_i^0 \exp(-\beta_D h d_i)$. Its minimum value, $\mathcal G_D=-\ln Z_D/\beta_D$, is the reduced form of the bracket once the domestic composition has been summed out. It is the free energy of the domestic subsystem, that is, the minimized cost of a domestic MWh once the cost of reallocation is included.

In the outer stage, substituting $\mathcal G_D$ leaves a one-dimensional problem in $f$: minimize $(1-f)\mathcal G_D+D_{\mathrm{B}}(f\Vert f^0)/\beta_F$. Since $\partial D_{\mathrm{B}}(f\Vert f^0)/\partial f=\ln[f/(1-f)]-\ln[f^0/(1-f^0)]$, the first-order condition sets this difference equal to $\beta_F\mathcal G_D$, and the strict convexity of $D_{\mathrm{B}}$ makes its solution unique. Solving for the two shares gives
\begin{equation}\label{eq:gibbsF}
  f=\frac{f^0}{Z_F},\quad 1-f=\frac{(1-f^0)\,e^{-\beta_F\mathcal G_D}}{Z_F},
\end{equation}
with partition function $Z_F=f^0+(1-f^0)\,e^{-\beta_F\mathcal G_D}$. Equation \eqref{eq:gibbsF} is the Gibbs reweighting of Eq. \eqref{eq:2} applied to the binary import decision: importing carries no charge and keeps its baseline weight, whereas a domestic MWh costs $\mathcal G_D$ and has its weight reduced by $e^{-\beta_F\mathcal G_D}$. The same operator thus acts at both levels, with $\beta_D$ and the rates $d_i$ inside the domestic group and $\beta_F$ and the cost $\mathcal G_D$ between the two groups. Dividing the two shares cancels $Z_F$:
\[
  \ln\frac{f}{1-f}=\ln\frac{f^0}{1-f^0}+\beta_F\mathcal G_D.
\]
The charge therefore reaches the import share only through $\mathcal G_D$. This log ratio also underlies the monthly regressions of Sec.~\ref{sec:monthly}, where $\ln[Q_{\mathrm{imp}}/(Q_{\mathrm{coal}}+Q_{\mathrm{gas}})]$ equals $\ln[f/(1-f)]$ because $Q_{\mathrm{imp}}/(Q_{\mathrm{coal}}+Q_{\mathrm{gas}})=f/(1-f)$ in the modeled supply.

Differentiating the two stages gives the local responses. The derivative of a free energy with respect to its field is the mean of the conjugate variable, so $\mathcal G_D'=\mu$, and Eq. \eqref{eq:3} applied within the domestic group gives $\mu'=-\beta_D v$. Differentiating the log ratio, with $d\ln[f/(1-f)]/dh=f'/[f(1-f)]$, then yields
\begin{equation}\label{eq:5}
  -\mu'=\beta_D v,\quad f'=\beta_F f(1-f)\mu.
\end{equation}

Equation \eqref{eq:5} contains the two responses that the rest of the paper compares. Domestic substitution is governed by the within-interval variance $v$, and the trade response by the binary variance $f(1-f)$ of the import indicator; each has the fluctuation-response form of Eq. \eqref{eq:3}, with its own scale. To express them in emissions, let $E_D=Q(1-f)\mu$ denote domestic emissions and $m$ the foreign emissions caused per extra MWh delivered, so that $E'_F=Qmf'$. We define the domestic and joint emission susceptibilities $\chi_{dd}=-E'_D/Q$ and $\chi_{dg}=-(E'_D+E'_F)/Q$, both positive when emissions fall; the subscripts name the attributes involved, for reasons that Sec.~\ref{sec:potential} makes clear. Product differentiation gives
\begin{equation}\label{eq:6}
  \chi_{dd}=(1-f)[\beta_D v+\beta_F f\mu^2],
\end{equation}
\begin{equation}\label{eq:7}
  \chi_{dg}=(1-f)[\beta_D v+\beta_F f\mu(\mu-m)].
\end{equation}
The domestic susceptibility has two nonnegative parts: fuel switching, proportional to $v$, and the displacement of domestic output by imports, proportional to $f\mu^2$. The joint susceptibility subtracts the emissions that the replacing imports generate abroad.

\textit{Proposition 1.} If $0<f<1$, $\mu>0$ and $r=\beta_D/\beta_F$, the marginal leakage ratio and the sign of the joint response satisfy
\begin{equation}\label{eq:8}
  L=\frac{E'_F}{-E'_D}=\frac{m}{\mu+rv/(f\mu)},
\end{equation}
\begin{equation}\label{eq:9}
  \chi_{dg}>0\quad\Longleftrightarrow\quad rv>f\mu(m-\mu).
\end{equation}
Equations \eqref{eq:8} and \eqref{eq:9} follow by dividing the two responses by positive common factors. They are two readings of the same comparison, since $L<1$ exactly when $\chi_{dg}>0$: the charge reduces joint emissions if and only if less than one tonne is emitted abroad per tonne avoided at home. When $m$ exceeds $\mu$, an additional imported MWh emits more abroad than the domestic MWh it displaces, so domestic substitution must be sufficiently strong for joint emissions to fall. The critical value of $r$ is then the ratio of the trade penalty $f\mu(m-\mu)$ to the domestic variance $v$. Under a binding aggregate import limit, $f'=0$ locally and only the domestic variance term survives. Finally, $L$ is undefined when domestic emissions do not respond.

Proposition 1 is local. For a finite change $\bar h$, the change in joint emissions is the negative integral of $Q\chi_{dg}$ from zero to $\bar h$, and both the active set and the variance may change along the path. Nothing in the sign criterion at $h=0$ fixes the sign of this integral. In particular, our local ratios cannot be extrapolated to the removal of the entire British tax. For the same reason, the counterfactual net flows of Refs. \cite{r15,r16} measure a different response from the changes in gross imports at the observed operating point considered here.

\subsection{Effective potential and reciprocity}\label{sec:potential}
The two stages define a nested free energy. Substituting Eq. \eqref{eq:gibbsF} into the outer problem gives its minimum value, $\mathcal G_F=-\ln Z_F/\beta_F$, just as $\mathcal G_D=-\ln Z_D/\beta_D$ summarizes the inner stage. The construction applies the operation $-\beta^{-1}\ln Z$ twice, first over the domestic composition and then over the import decision. In the language of discrete choice it is a nested logit, in which $\mathcal G_D$ is the inclusive value of the domestic nest \cite{mcfadden1978,r12}.

The charge is conjugate only to taxable emissions. To obtain physical emissions as a derivative as well, we add an auxiliary field $k$ that charges the physical attribute $g$ of every source, imports included, and evaluate all derivatives at $k=0$. The energy of source $i$ becomes $hd_i+kg_i$, so domestic sources face the field $h+k$ and an imported MWh costs $km$:
\begin{equation}\label{eq:GF}
  \begin{split}
  \mathcal G_F(h,k)=-\frac{1}{\beta_F}\ln\Big[&f^0e^{-\beta_F km}\\
  &+(1-f^0)\,e^{-\beta_F\mathcal G_D(h+k)}\Big].
  \end{split}
\end{equation}
By the envelope theorem, $\partial_h\mathcal G_F=\mathbb E[d]=E_D/Q$ and $\partial_k\mathcal G_F=\mathbb E[g]=(E_D+E_F)/Q$. The charge and the auxiliary field thus act as generalized forces, whose conjugate displacements are taxable and physical emissions per MWh.

The second derivatives define the susceptibility matrix $\chi_{ab}=-\partial_a\partial_b\mathcal G_F$, with each field labeled by the attribute it charges, $a,b\in\{d,g\}$. Differentiating Eq. \eqref{eq:GF} gives
\begin{equation}\label{eq:chi}
  \chi_{ab}=(1-f)\left[\beta_D\operatorname{Cov}_w(a,b)+\beta_F f\,\Delta a\,\Delta b\right],
\end{equation}
where $\operatorname{Cov}_w$ is the covariance among domestic sources under $w$ and $\Delta a$ is the domestic mean of $a$ minus its value for imports, so that $\Delta d=\mu$ and $\Delta g=\mu-m$. Since $g_i=d_i$ at home, $\operatorname{Cov}_w(a,b)=v$ for every pair. Equation \eqref{eq:chi} therefore reproduces $\chi_{dd}$ and $\chi_{dg}$ of Eqs. \eqref{eq:6} and \eqref{eq:7} and adds the physical susceptibility $\chi_{gg}=(1-f)[\beta_D v+\beta_F f(\mu-m)^2]$. At equal scales it reduces to $\chi_{ab}=\beta\operatorname{Cov}(a,b)$, which is Eq. \eqref{eq:3}, because the law of total covariance splits $\operatorname{Cov}(a,b)$ into the same within-group and between-group parts. With two scales, each part is weighted by its own scale.

Three consequences follow. First, the mixed derivatives of $\mathcal G_F$ coincide, which yields the Maxwell relation \cite{callen1985}
\begin{equation}\label{eq:maxwell}
  \frac{\partial\,\mathbb E[g]}{\partial h}=\frac{\partial\,\mathbb E[d]}{\partial k}.
\end{equation}
The response of joint emissions to the domestic charge thus equals the response of taxable domestic emissions to a charge on all physical emissions, such as a full border adjustment. This reciprocity is not automatic in a system held at two temperatures; it holds here because the nested problem has a potential. Second, $\mathcal G$ is affine in $(h,k)$ for given shares, so its minimum $\mathcal G_F$ is concave and the matrix $\chi$ is positive semidefinite. The diagonal elements $\chi_{dd}$ and $\chi_{gg}$ are therefore nonnegative, as stability requires, whereas the off-diagonal element $\chi_{dg}$ has no definite sign. Proposition 1 can then be restated: the charge reduces joint emissions if and only if the cross-susceptibility between taxable and physical emissions is positive, and leakage is possible because a cross-response is not constrained in sign. Third, positive semidefiniteness implies $\chi_{dg}^2\le\chi_{dd}\chi_{gg}$. Since $L=1-\chi_{dg}/\chi_{dd}$,
\begin{equation}\label{eq:Lbound}
  |1-L|\le\sqrt{\chi_{gg}/\chi_{dd}},
\end{equation}
so the leakage ratio cannot depart from one by more than the square root of the ratio of the physical to the taxable susceptibility.

We introduced $k$ to generate responses, as source terms generate correlation functions, but the field also has an institutional counterpart. Over our sample, British generators paid the EU allowance price together with the CPS, whereas generators abroad paid the allowance price alone. To the extent that the allowance cost of the marginal foreign plant passes through to import prices, the allowance price acts as $k$ and the CPS as $h$. More generally, when the home carbon price exceeds the foreign one, the foreign price acts as the common field $k$ and the difference as the differential field $h$. Because $\chi_{gg}\ge0$, a marginal increase in the common component never raises joint emissions, whereas an increase in the differential component can. Leakage is therefore a property of the asymmetry between the two prices rather than of their level.

The same structure clarifies border adjustments. Suppose that imports are charged $h$ at a declared or default intensity $\tilde m$, as the EU Carbon Border Adjustment Mechanism does for imported electricity \cite{cbam2023}. Imports then carry the taxable attribute $\tilde m$ instead of zero, so that $\Delta d=\mu-\tilde m$ in Eq. \eqref{eq:chi}, and
\begin{equation}\label{eq:cbam}
  \chi_{dg}=(1-f)\left[\beta_D v+\beta_F f(\mu-\tilde m)(\mu-m)\right].
\end{equation}
If $\tilde m=m$, the policy charges physical emissions, the trade term is a square and $\chi_{dg}\ge0$ for every $r$, so an exact border adjustment removes local leakage. If $\tilde m$ and $m$ lie on opposite sides of $\mu$, as when imports are charged at the average intensity of a low-carbon system while the marginal foreign response is fossil, the trade term is negative and the sign again depends on the scales, through $rv>f(\mu-\tilde m)(m-\mu)$. With $\tilde m=0$ this is Eq. \eqref{eq:9}. A border adjustment therefore closes leakage only to the extent that it charges marginal rather than average emissions.

These relations hold locally, at the observed operating point, and none is a separate empirical prediction. Concavity, and hence the sign restrictions and Eq. \eqref{eq:Lbound}, survive locally fixed linear constraints, including the fixed routes of Sec.~\ref{sec:capacity}.

\section{Aggregation and information}\label{sec:aggregation}
The criterion of Proposition 1 holds interval by interval. Applying it to data requires aggregation over many intervals and, because the gas series is not disaggregated, over technologies. This section shows that both forms of aggregation change the information that enters the threshold, and then asks how far the origin of marginal imports would have to move to reverse a prediction.

\subsection{What a pooled observation changes}
This subsection builds the aggregate criterion used with the data and shows that pooling intervals before computing it overstates the scope for substitution. Before aggregating, we identify which property of the domestic distribution enters the response. Entropy, the usual summary of a generation mix \cite{kaczmarek2026}, is not that property. Consider two domestic technologies with equal shares, so that the entropy of $w$ is $\ln 2$, and intensities of either (0.6, 0.6) or (0.4, 0.8). Both pairs have the same entropy and the same mean, $\mu=0.6$, but only the second has a positive variance, $v=0.04$. With $f=0.1$, $m=0.9$ and $r=1$, Eq. \eqref{eq:8} gives $L=1.500$ for the first pair and $L=0.711$ for the second, so the charge raises joint emissions in the first case and lowers them in the second. Two mixes that entropy cannot distinguish thus imply opposite signs for the joint response. The relevant statistic is the variance, and the spread of available rates bounds it. With domestic rates between $d_{\min}$ and $d_{\max}$, averaging the nonnegative quantity $(d-d_{\min})(d_{\max}-d)$ over domestic sources gives $v\leq(d_{\max}-\mu)(\mu-d_{\min})$ \cite{r25}. Substitution is therefore limited whenever the mean lies close to either extreme, as when domestic supply is almost entirely gas.

To aggregate, define for interval $k$ the quantity $u=(1-f)\mu$ and the following components, suppressing the time index:
\begin{equation}\label{eq:10}
  A=(1-f)v,\quad J=fu.
\end{equation}
Write $S(X)=\sum_k Q_k X_k$ and $T=A+\mu J$, which is the variance of $d$ within the interval: $A$ comes from differences among domestic sources and $\mu J=f(1-f)\mu^2$ from the split between imports and domestic supply. If the scales are constant across intervals, substituting Eq. \eqref{eq:10} into Eq. \eqref{eq:7} gives, when $S(A)>0$, the aggregate criterion
\begin{equation}\label{eq:11}
  r>r^*=\frac{S[(m-\mu)J]}{S(A)}.
\end{equation}
If $S(A)=0$, the sign of $S[(\mu-m)J]$ applies directly. The aggregate leakage ratio is $S(mJ)/S(rA+\mu J)$ when the denominator is positive. Neither counting months nor averaging local ratios yields this object, which is a ratio of energy-weighted sums.

The components in Eq. \eqref{eq:10} are computed within each interval. A coarser data set, however, observes only pooled distributions, and the following result shows what pooling adds.

\textit{Proposition 2.} Pooling intervals at the energy weights $\omega_k=Q_k/\sum_j Q_j$ adds a between-interval variance to the common-scale response:
\begin{equation}\label{eq:12}
  T_{\mathrm{agg}}-\mathbb E_{\omega}[T]=\operatorname{Var}_{\omega}(u).
\end{equation}
Equation \eqref{eq:12} follows from the law of total variance applied to $d$, whose within-interval variance is $T$ and whose conditional mean is $u$. The trade term behaves differently: $J_{\mathrm{agg}}-\mathbb E_\omega[J]=-\operatorname{Cov}_\omega(f,u)$, which can have either sign. Temporal resolution therefore affects the response and the sign threshold differently \cite{r26}.

An analogous decomposition holds within the domestic group. Let $\nu$ weight each interval by domestic output, normalized by total domestic output, and let $\bar f$ be the aggregate import share. The difference between aggregated $A$ and the energy-weighted mean of $A$ then equals $(1-\bar f)\operatorname{Var}_{\nu}(\mu)$, so the upward bias in the internal term survives even when domestic and foreign responses have different scales.

These formulas compare a pooled distribution with the collection of interval distributions. They do not presume that all generators observed within a half hour can adjust freely, and additional restrictions on their flexibility could reduce the response further.

\subsection{Aggregating domestic technologies}\label{sec:techpool}
Pooling across time inflates the internal term; pooling across technologies has the opposite effect. This subsection quantifies the substitution that is lost when technologies operating at the same time are merged into a single class. Let a share $x$ of gas generation be open cycle and the remainder combined cycle, with intensity difference $\Delta$, and denote the share of gas in all modeled supply by $s$. Pooling both technologies at their mean intensity preserves $\mu$ and $J$. If both are available for adjustment, however, the variance decomposition within gas gives
\begin{equation}\label{eq:13}
  A_{\mathrm{split}}-A_{\mathrm{pooled}}=sx(1-x)\Delta^2.
\end{equation}
The right-hand side is nonnegative. Temporal pooling can thus overstate substitution possibilities, whereas technology pooling can suppress them. Equation \eqref{eq:13} isolates the effect of allowing substitution within gas while holding its average factor constant. Which interpretation is appropriate depends on an assumption about which units can respond.

\subsection{How far must marginal imports move?}
The threshold also depends on where additional imports come from. Because that origin is not observed, this subsection measures how sensitive a prediction is to it, as the smallest change in route shares that would reverse the sign. Let $m_{\mathrm{NL}}$ and $m_{\mathrm{FR}}$ be fixed Dutch and French marginal factors, with $m_{\mathrm{FR}}>m_{\mathrm{NL}}$. Conditional on the total import response, let $y_{k}$ be the share of additional imports arriving on the French link. For $S(J)>0$, the appropriate weight is $\pi_k=Q_k J_k/S(J)$, and we define $Y=\sum_k\pi_k y_k$. At equality in Eq. \eqref{eq:11},
\begin{equation}\label{eq:14}
  Y^*=\frac{S(rA+\mu J)/S(J)-m_{\mathrm{NL}}}{m_{\mathrm{FR}}-m_{\mathrm{NL}}}.
\end{equation}
This follows by substituting $m_k=m_{\mathrm{NL}}+(m_{\mathrm{FR}}-m_{\mathrm{NL}})y_k$. We allow the route shares to deviate from their baseline values $y_k^0$ while holding $A$, $\mu$ and $J$ fixed. The minimum weighted divergence from $y^0$ that attains $Y^{*}$ solves
\begin{equation}\label{eq:15}
  \min\sum_k \pi_k D_{\mathrm{B}}(y_k\Vert y_k^0),\quad \sum_k\pi_k y_k=Y^*.
\end{equation}
On interior routes, the first-order condition shifts log odds by a common multiplier $\lambda$, which a one-dimensional search determines. Shares at zero and one remain fixed for any finite divergence, so the attainable interval runs from the total weight of intervals with $y_k^0=1$ to one minus that of intervals with $y_k^0=0$. This calculation measures the sensitivity of a prediction to the origin of marginal imports; it does not solve the dispatch problem.

Two experiments must therefore be distinguished. Reassigning a given inflow response across routes changes its emissions per MWh, whereas holding one link fixed can also change the size of that response. The latter case requires a new optimization over the remaining routes, which we develop in Sec.~\ref{sec:capacity} after introducing the data.

\begin{table*}[t]
\caption{Number of months, out of the 57 from April 2015 to December 2019, in which a marginal increase in the charge raises joint emissions, for three scale ratios $r$. The last two columns give the full-period critical ratio $r^*$ and the leakage ratio $L$ at $r=1$, both from energy-weighted half-hourly responses.}
\label{tab:I}
\centering
\begin{tabular*}{\textwidth}{@{\extracolsep{\fill}}lrrrrr}\toprule
Gas assumption & $r=0.5$ & $r=1$ & $r=2$ & Critical $r^*$ & Ratio $L$ \\ \midrule
Combined cycle & 35 & 22 & 17 & 0.585 & 0.767 \\
Open cycle & 49 & 36 & 30 & 1.389 & 1.058 \\
\bottomrule
\end{tabular*}
\end{table*}
\section{British electricity supply}\label{sec:data}
The aggregate criterion of Sec.~\ref{sec:aggregation} requires, for each interval, the import share, the mean and variance of domestic intensities and the marginal emissions of imports. This section constructs these quantities for Britain.

\subsection{Coverage and construction}
The panel covers all 140,256 settlement half hours from 2012 through 2019. Modeled supply consists of British coal and gas generation and of imports on the IFA (France) and BritNed (Netherlands) interconnectors \cite{r22,r27}. Timestamps are aligned on the British settlement clock, and MW readings are converted to energy over 0.5~h. Exports, nuclear, renewables and other links are held fixed, as Sec.~\ref{sec:model} assumes.

Emission rates are the factors that the British system operator uses to compute grid carbon intensity: 0.937 t~CO$_{2}$/MWh for coal, 0.394 for combined-cycle gas (CCGT) and 0.651 for open-cycle gas (OCGT) \cite{r28}. Each factor combines the DUKES CO$_{2}$ emission factor of the fuel with the output-weighted average efficiency of British plants of that type, so it is a fleet average rather than a plant-specific rate. Because the GAS series does not separate the two gas technologies, we define two scenarios that treat all gas as one or the other. Unit classifications \cite{r29} could refine the split, as Sec.~\ref{sec:gas} discusses.

The composition of supply changed markedly over the sample. Under CCGT and equal scales, domestic substitution supplied $S(A)/S(T)=68.55\%$ of the response in 2012 and 37.31\% in 2019, while the energy-weighted mean of $T$ fell from 0.0924 to 0.0302 (t~CO$_{2}$/MWh)$^{2}$. Domestic substitution thus accounts for a shrinking share of a shrinking response, which underlies the annual results below.

The monthly analysis of Sec.~\ref{sec:monthly} also uses the statutory CPS rates \cite{r30} and quarterly fuel prices \cite{r31}.

\begin{figure*}[t]
  \centering
  \includegraphics[width=0.95\textwidth]{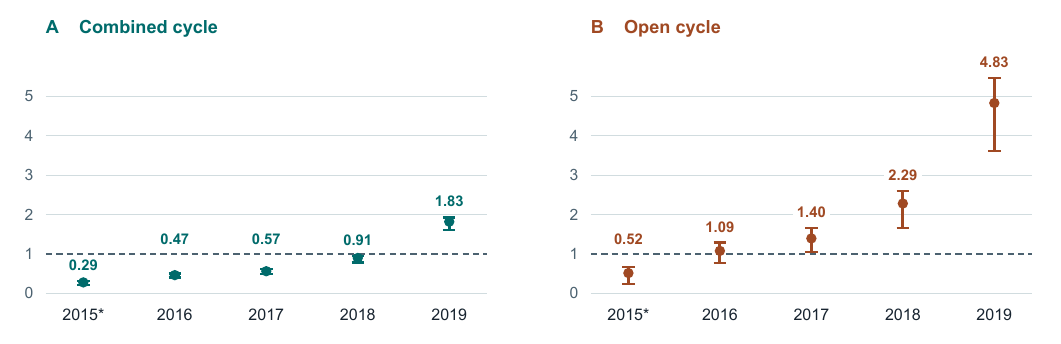}
  \caption{Critical scale ratio $r^*$ by year, treating all gas as combined cycle (A) or open cycle (B). Dots weight the two links by gross inflows in each half hour; bars span the values obtained by assigning all marginal imports to one link or the other, which relaxes the fixed-support restriction. Above the dashed line, $r^*>1$ and the charge raises joint emissions at equal scales. The 2015 sample (*) starts in April.}
\label{fig:1}
\end{figure*}
\subsection{Conditional response}
The joint response also requires the emissions caused abroad by additional imports. We take marginal emission factors of 0.90 t~CO$_{2}$/MWh for IFA and 0.82 for BritNed from Guo and Newbery \cite{r15}, whose estimates rest on assumptions about allowance-price pass-through. In each half hour, $m$ is the average of the two factors weighted by positive inflows. The benchmark covers the 83,330 half hours from April 2015 through December 2019; in 1,916 of them neither link imports, so $J=0$ and the interval contributes no trade response.

At equal scales, the model yields 0.767 tonnes emitted abroad per tonne avoided at home under CCGT and 1.058 under OCGT, so the two gas scenarios predict opposite signs for the joint response (Table~\ref{tab:I}). Both ratios are local derivatives for the modeled supply, not the economy-wide effect of introducing the CPS.

Table~\ref{tab:I} also counts the months in which joint emissions rise, treating each month equally. The full-period criterion instead weights each month by its contribution to the derivative. To gauge its sensitivity to the sample, we drop each year in turn, including the partial year 2015. The critical ratio then ranges over 0.497--0.727 under CCGT and 1.146--1.805 under OCGT, and at $r=1$ the full-period signs survive every omission.

\section{Robustness of the sign}\label{sec:robustness}
Beyond the omission of single years, we test whether the signs hold within individual years, under alternative origins of marginal imports, at coarser temporal resolutions and under other gas classifications.

\subsection{Variation across years and routes}
Annual thresholds are far less stable than the full-period one. Under CCGT the threshold rises from 0.906 in 2018 to 1.826 in 2019 (Fig.~\ref{fig:1}). Letting the French share of marginal imports range from zero to one places the 2018 threshold between 0.791 and 0.965 and the 2019 threshold between 1.614 and 1.935. At $r=1$, the sign therefore changes between these two years for every route mix in Fig.~\ref{fig:1}. The comparison, however, holds both marginal factors and the total trade response fixed, so it need not survive restrictions on individual links (Sec.~\ref{sec:capacity}).

Over the full 57 months, the route mix cannot reverse the CCGT prediction at equal scales: the break-even foreign factor, 1.134 t~CO$_{2}$/MWh, exceeds both route factors. Under OCGT the break-even factor is 0.823, barely above the Dutch factor, so the French share of the marginal response would have to fall from 62.80\% at the reference to 3.48\%. Intervals in which only IFA imports keep a French share of one, which sets a floor of 3.07\%, and reaching 3.48\% requires a divergence of 0.968 nats per unit of modeled trade response [Eq.~\eqref{eq:15}]. Such an extreme reallocation may be physically infeasible.

Temporal aggregation also matters. Under CCGT, pooling half hours into months raises $T$ by 1.88\% and $A$ by 3.17\% over 2012--2019, as Proposition 2 predicts. Small on average, the bias can still decide the sign of a month: in February 2018, pooling lowers the OCGT threshold from 1.101 to 0.992, which reverses the sign at $r=1$.

\begin{figure*}[t]
  \centering
  \includegraphics[width=0.95\textwidth]{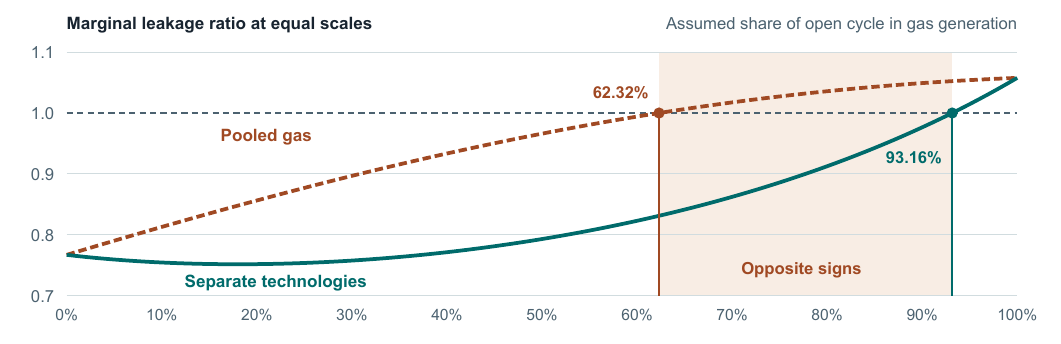}
  \caption{Leakage ratio $L$ at equal scales, April 2015 to December 2019, as a function of an open-cycle share of gas common to all half hours. Pooled gas uses a single category at its weighted factor; separate technologies let combined and open cycle adjust independently. Above the dashed line, $L>1$ and the charge raises joint emissions. In the shaded range between the two break-even shares, the models predict opposite signs from identical baseline emissions.}
\label{fig:2}
\end{figure*}
\subsection{How the gas classification affects the sign}\label{sec:gas}
Section~\ref{sec:techpool} showed that pooling technologies suppresses the internal term. To gauge the size of this effect, we vary the open-cycle share $x$ uniformly across intervals, holding the gas output of each half hour fixed, and compare a single gas category at its weighted factor with two separately adjustable technologies. Equation \eqref{eq:13} gives the resulting difference in the internal term for every interval.

At equal scales, the sign changes at an open-cycle share of 62.32\% with a single gas category but only at 93.16\% with separate categories. At a share of 70\%, the respective leakage ratios are 1.017 and 0.862 (Fig.~\ref{fig:2}). Both models assign identical emissions to the baseline; they differ only in the substitutions permitted after a price change.

The break-even shares are the roots in $x$ of $S[(m-\mu)J-A]$, which is quadratic in $x$ when gas output is fixed and $x$ is common to all intervals, and each specification has exactly one root in the unit interval. The sign is therefore sensitive to classification, but the data give no indication that the historical share lay near either root.

Settling the question requires a unit-level analysis of which gas technologies can substitute for each other at short notice. Refining the classification while granting every technology full flexibility would overstate switching whenever a unit is already at its operating limit. Whether each interconnector could carry additional flow is the analogous question for imports, and the subject of Sec.~\ref{sec:capacity}.

\begin{table*}[t]
\caption{Critical ratio $r^*$, April 2015 to December 2019, under alternative treatments of the flow data. Each column changes one assumption relative to the free benchmark, in which both links adjust. Matched scales inflows to official quarterly gross imports (Table~\ref{tab:III}), and Exclusion drops the two quarters with the largest net gaps, 2017 Q1 and 2018 Q4. The last three columns fix a link in every half hour in which its inflow reaches the stated fraction of its reference limit, with the reported IFA restrictions (Sec.~\ref{sec:capacity}).}
\label{tab:II}
\centering
\begin{tabular*}{\textwidth}{@{\extracolsep{\fill}}lrrrrrr}\toprule
Gas assumption & Free & Matched & Exclusion & 95\% & 99\% & 100\% \\ \midrule
Combined cycle & 0.585 & 0.576 & 0.613 & 0.259 & 0.298 & 0.518 \\
Open cycle & 1.389 & 1.369 & 1.459 & 0.637 & 0.719 & 1.261 \\
\bottomrule
\end{tabular*}
\end{table*}
\section{Flows and capacity constraints}\label{sec:capacity}
Restricting individual links requires reliable flows and a view of when each link could have carried more. We first reconcile the flow data with official statistics, then document available capacity, and finally derive bounds on the threshold.

\subsection{Reconciling two data sources}
Annual net trade in our panel differs from DUKES \cite{r20,r21}. To rule out an extraction error, we rebuilt the panel from the separate national generation and settlement files \cite{r22,r27}: all 561,024 readings of the four series match, including both clock changes in each year. The discrepancies therefore originate in the sources, and we locate them by comparing gross inflows, gross outflows and net trade with Energy Trends \cite{r32} for each of the 64 link-quarters.

The largest gaps fall in two link-quarters. The French net excess of 628.7 GWh in 2017 arises almost entirely in the first quarter (627.7 GWh), with 630.2 GWh more imports and 2.5 GWh more exports than Energy Trends. The Dutch gap in 2018 is concentrated in the fourth quarter, with 373.4 GWh more imports and 15.9 GWh fewer exports.

We retain the original series and treat the discrepancies as a sensitivity test (Table~\ref{tab:II}). The matched series scales positive readings on each link by the ratio of published to recorded quarterly gross imports; exports are reconciled separately, for accounting only. The Exclusion column drops 2017 Q1 and 2018 Q4 and gives 0.613 and 1.459; dropping also 2016 Q2, the third quarter with a net gap above 100 GWh (Table~\ref{tab:III}), gives 0.599 and 1.422. The sign at equal scales survives all three treatments, although the data do not reveal the cause of the discrepancies.

\subsection{Evidence on available capacity}
Fixing a link requires a limit against which to judge its flows. We use nominal import limits of 2 GW for IFA and 1 GW for BritNed. The detailed winter review \cite{r33} records storm damage to IFA, so we lower its limit to 1 GW from 21 November 2016 through 15 February 2017 and to 1.5 GW from 17 to 28 February, using complete local days only. Only four of the 4,752 readings in these periods exceed the reduced limits, by at most 3 MW, which supports the dated restrictions.

Planned outages are a less reliable guide. Of the eleven planned windows in the summer outlooks \cite{r34,r35,r36}, those for BritNed closures saw positive imports in 224 of their 576 half hours, so we treat plans separately from reported restrictions. Utilization close to a limit remains informative even when it cannot establish that an additional MWh was infeasible, which motivates the cutoff rules of Table~\ref{tab:II} and Fig.~\ref{fig:3}.

\begin{table*}[t]
\caption{Link-quarters whose net trade differs by more than 100 GWh between NESO data and Energy Trends \cite{r32}. Imports, exports and net are differences, NESO minus Energy Trends, in GWh, with net equal to imports less exports. The multiplier scales positive half-hourly inflows in the matched series of Table~\ref{tab:II}.}
\label{tab:III}
\centering
\begin{tabular*}{\textwidth}{@{\extracolsep{\fill}}lrrrrr}\toprule
Quarter & Link & Imports & Exports & Net & Multiplier \\ \midrule
2016 Q2 & IFA & 164.5325 & 0.0000 & 164.5325 & 0.9553 \\
2016 Q2 & BritNed & 101.1635 & 0.0000 & 101.1635 & 0.9468 \\
2017 Q1 & IFA & 630.2010 & 2.5120 & 627.6890 & 0.6682 \\
2018 Q4 & BritNed & 373.3525 & $-15.8750$ & 389.2275 & 0.7707 \\
\bottomrule
\end{tabular*}
\end{table*}
\subsection{Bounds with individual routes fixed}
We now allow individual links to be fixed. Let $f_{j}$ be the share on link $j$, $U$ the set of links free to adjust and $z$ the total share on the fixed links, and assume $1-f>0$. The binary divergence in Eq. \eqref{eq:4} is replaced by the divergence over the domestic share and each $f_{j}$, at the common scale $\beta_{F}$, with every share outside $U$ held fixed.

After minimization over domestic technologies, the free mass $1-z$ is distributed in proportion to baseline weights, with the domestic weight multiplied by $\exp(-\beta_F \mathcal G_D)$ as in Eq. \eqref{eq:gibbsF}. Since $\mathcal G_D'=\mu$, each free link responds as
\begin{equation}\label{eq:16}
  f'_j=\beta_F\mu\frac{(1-f) f_j}{1-z},\qquad j\in U.
\end{equation}
and each fixed link not at all. With marginal factor $m_j$ for link $j$, combining the domestic and foreign derivatives gives $\chi_{dg}/\beta_F=rA-H(U)$, where
\begin{equation}\label{eq:17}
  H(U)=\frac{(1-f)\mu}{1-z}\sum_{j\in U}f_j(m_j-\mu).
\end{equation}
When every link is free, $z=0$ and $H(U)=(m-\mu)J$, which recovers the binary model of Sec.~\ref{sec:model}.

\textit{Proposition 3.} With $S(A)>0$ and independently chosen free sets in each interval, the smallest and largest possible critical ratios are
\begin{equation}\label{eq:18}
  \frac{S(\min_U H)}{S(A)}\quad\text{and}\quad\frac{S(\max_U H)}{S(A)}.
\end{equation}
The proof is immediate. The denominator does not depend on the free sets, and each term of the numerator depends only on the set of its own interval, so the numerator is minimized or maximized interval by interval and both endpoints are attained. Constraints that link intervals, such as ramping or linked schedules, or limits on domestic units would change this class. Numerically, we enumerate all four subsets per interval and check their derivatives by finite differences.

For the full period, the largest critical ratios are 0.584605 under CCGT and 1.389843 under OCGT. They exceed the free-link values of 0.584603 and 1.389010 only marginally, because fixing a link raises $H$ only in intervals where its marginal factor lies below, or barely above, $\mu$. Fixing both links sets $H=0$, so the lower bound is zero, or slightly negative when a link has a lower marginal factor than domestic supply. Only the CCGT scenario therefore predicts a reduction at $r=1$ for every pattern of link restrictions.

Link restrictions are not the only possible limit on flexibility. If only a common fraction $\theta$ of the internal response is feasible, $r$ is replaced by $\theta r$. With $r=1$, the full-period CCGT result at the central factors then holds whenever $\theta$ exceeds the upper bound of 0.585, so retaining 60\% of domestic flexibility suffices. How much flexibility was actually available remains open, which brings us to the scales themselves.

\section{Monthly evidence}\label{sec:monthly}
The analysis so far leaves $r$ unknown. This section asks whether monthly data can estimate the two scales.

\subsection{Estimating the two associations}
Write $Q_{\mathrm{coal}}$ and $Q_{\mathrm{gas}}$ for monthly coal and gas output, $Q_{\mathrm{imp}}$ for total positive imports on the two links and $h$ for the monthly charge in GBP per tonne. Under the Gibbs shares of Sec.~\ref{sec:model}, the charge moves $\ln(Q_{\mathrm{coal}}/Q_{\mathrm{gas}})$ in proportion to the gap between the coal and CCGT intensities, so we regress this log ratio on $-0.543h$, and its slope corresponds to $\beta_D$. For $\ln[Q_{\mathrm{imp}}/(Q_{\mathrm{coal}}+Q_{\mathrm{gas}})]$, the exposure is $h$ times the previous month's domestic intensity under CCGT, the regression also controls for that lagged intensity, and the slope corresponds to $\beta_F$. Under this literal static reading, both slopes should be positive.

For channel $c$ and month $t$, let $\eta_{ct}$ be the log ratio, $\xi_{ct}$ the exposure, $\alpha_{c\ell}$ the effect of calendar month $\ell$ and $W_{ct}$ the remaining controls. We estimate
\begin{equation}\label{eq:19}
  \eta_{ct}=\alpha_{c\ell}+\rho_c \eta_{c,t-1}+b_c \xi_{ct}+W'_{ct}\gamma_c+\varepsilon_{ct}.
\end{equation}
The controls $W_{ct}$ are mean demand in GW, quarterly purchase prices of coal and gas excluding CPS and, unless otherwise specified, a linear trend. We use ordinary least squares with Bartlett HAC standard errors \cite{r37}, six lags and the variance correction $n/(n-K)$ for $K$ coefficients. The first three rows of Table~\ref{tab:IV} reproduce, to four decimal places, the six coefficients and standard errors of our earlier unpublished specification.

The demand control requires care. Transmission system demand (TSD) includes exports \cite{r22}, which the model holds fixed, and its 335 zero readings in 2012 coincide with positive national demand (ND), so they are missing values rather than zero demand. We therefore treat the zeros as missing in one test and replace TSD by ND in another; the domestic coefficient remains negative in both.

\begin{table*}[t]
\caption{Exposure slopes $b_c$ of Eq.~\eqref{eq:19} for the domestic and trade channels, in MWh/GBP, with Bartlett HAC standard errors. Rows give the demand control (TSD or ND) and the last year of the sample, which starts in February 2012 and ends in December of that year, or in December 2019 otherwise. TSD excluding zeros drops the 335 zero readings of 2012, matched imports use the series of Table~\ref{tab:II}, and the outage control is the monthly mean loss of IFA capacity, in GW, implied by the dated winter restrictions. The slopes are descriptive associations, not causal effects.}
\label{tab:IV}
\centering
\begin{tabular*}{\textwidth}{@{\extracolsep{\fill}}lrrrrrr}\toprule
Demand and sample & Months & Trend & Domestic & SE & Trade & SE \\ \midrule
TSD to 2016 & 59 & Yes & $-0.0588$ & 0.0568 & 0.0185 & 0.0282 \\
TSD to 2019 & 95 & Yes & $-0.1180$ & 0.0613 & 0.0435 & 0.0178 \\
TSD to 2019 & 95 & No & $-0.0083$ & 0.0368 & 0.0456 & 0.0171 \\
TSD excluding zeros & 95 & Yes & $-0.1413$ & 0.0578 & 0.0337 & 0.0172 \\
ND to 2015 & 47 & Yes & 0.0336 & 0.0337 & $-0.0942$ & 0.0211 \\
ND to 2018 & 83 & Yes & $-0.1526$ & 0.0479 & $-0.0179$ & 0.0256 \\
ND to 2019 & 95 & Yes & $-0.1382$ & 0.0573 & 0.0365 & 0.0182 \\
ND to 2019 & 95 & No & $-0.0423$ & 0.0311 & 0.0371 & 0.0169 \\
ND, matched imports & 95 & Yes & $-0.1382$ & 0.0573 & 0.0318 & 0.0182 \\
ND, outage control & 95 & Yes & $-0.1379$ & 0.0588 & 0.0518 & 0.0163 \\
\bottomrule
\end{tabular*}
\end{table*}
\subsection{Diagnosing the domestic sign}
A negative domestic slope contradicts the static reading, but little variation is available to identify it. The CPS rose to 4.94, 9.55 and 18.08 GBP per tonne in April of 2013, 2014 and 2015, fell to 18.00 in April 2016 and then stayed fixed \cite{r30}. Aggregating hundreds of thousands of half-hourly readings cannot add tax changes.

The controls absorb most of what remains: with ND and a trend, they explain 92.1\% of the variation in domestic exposure. After residualizing exposure and outcome on the controls, the slope equals their cross-product divided by the residual sum of squares of exposure, which splits it into monthly contributions. Months in 2018 and 2019 contribute $-0.0842$ of the total $-0.1382$, although the rate was constant in those years. The EU allowance price, which rose sharply in 2018 and is not among the controls, is one candidate for this variation; in the model it acts as the common field $k$ of Sec.~\ref{sec:potential}.

The sign is nonetheless robust to specification. Without the trend, the domestic slope shrinks to $-0.0423$ but stays negative. In first differences, with a lagged difference, seasonal indicators and differenced controls, it is $-0.2411$ (0.0827) over 92 common months, with a trade slope of 0.0594 (0.0404).

A comparison around the April rate changes points the same way. Between the 28 days before and the 28 days from April 1, coal's share of the two fuels fell by 0.67 percentage points on average in 2013--2015, when the rate rose, and by 8.61 points in the other five years. Seasonality and concurrent shocks limit this comparison.

The trade slope is fragile as well and changes sign when 2019 is omitted. Because neither regression isolates an exogenous change in the price wedge, we report the conflicting evidence and leave $r$ uncalibrated; the interpretation that follows treats $r$ as a free parameter.

\section{Interpretation}\label{sec:interpretation}
\subsection{Why the 2019 result is conditional}
The most striking annual pattern is the doubling of the CCGT threshold between 2018 and 2019. Coal's share of coal and gas output fell from 11.79\% to 4.93\%, and under CCGT the energy-weighted $A$ fell from 0.02303 to 0.01127, while $H$ with both links free barely moved, from 0.02087 to 0.02058. Since $r^*=S(H)/S(A)$, the threshold doubles because the scope for domestic switching halves; the calculation does not establish that decarbonization causes leakage.

Nor is the relation between decarbonization and switching potential monotonic, because a smaller coal share need not shrink $v$. With two fuels and a coal share $\kappa$, the variance is $\kappa(1-\kappa)$ times the squared gap between their emission rates. Moving from 90\% coal to 50\% therefore raises the variance, whereas moving from 50\% toward zero lowers it, as in Britain over 2018--2019.

\begin{figure*}[t]
  \centering
  \includegraphics[width=0.95\textwidth]{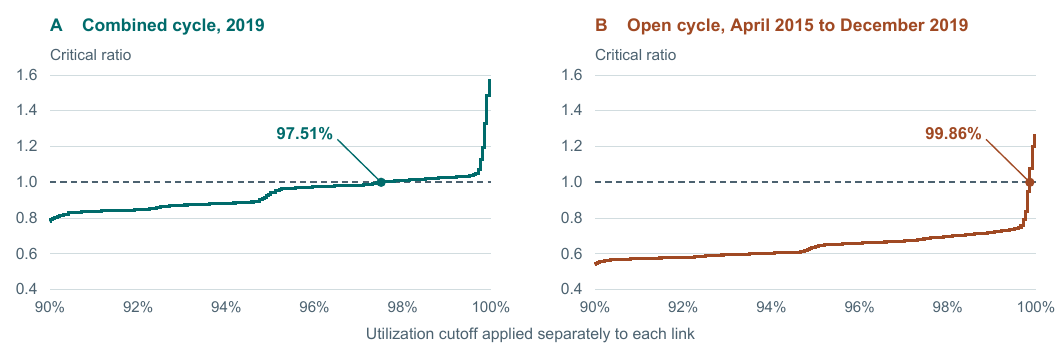}
  \caption{Critical ratio $r^*$ when each link is held fixed in every half hour in which its inflow reaches the given fraction of its reference limit, for combined-cycle gas in 2019 (A) and open-cycle gas from April 2015 to December 2019 (B). Labels mark the lowest cutoff, on a grid of 0.01 percentage points, at which $r^*$ exceeds one. The cutoffs define a rule; actual congestion is unobserved.}
\label{fig:3}
\end{figure*}

The 2019 sign is also sensitive to capacity. In Fig.~\ref{fig:3}(A), which fixes a link whenever its inflow reaches a given fraction of its reference limit, the 2019 critical ratio is 0.932 at 95\% and 1.026 at 99\%; adding the planned outages lowers the latter to 0.975. The 95\% rule thus predicts a reduction at equal scales and the 99\% rule with only reported outages an increase, although neither cutoff measures effective capacity. For OCGT over the full period [Fig.~\ref{fig:3}(B)], the critical ratio exceeds one only for cutoffs of 99.86\% or higher, when links are almost never fixed.

The omitted Belgian link does not restore the reduction either. The NEMO interconnector began operating on 31 January 2019 and delivered 5.323 TWh of imports that year \cite{r22,r36}. Adding it as a third free link keeps the 2019 CCGT threshold above one, between 1.281 and 2.406 for any marginal factor from 0 to 1 t~CO$_{2}$/MWh, so the predicted increase at equal scales survives.

\subsection{What the data can establish}
Two uncertainties remain: the inputs and the identification of $r$. For the inputs, letting the two foreign factors vary by 1.96 times their reported uncertainties of 0.055 and 0.046 \cite{r15} raises the full-period CCGT upper bound to 0.744, still below one. Because $H$ is nondecreasing in every marginal factor, the extreme is attained with both factors at their upper values. The range is a sensitivity bound, not a joint confidence interval.

Identifying $r$ would require a causal test with comparable intervals, exogenous price variation, observed spare capacity, unit availability and controls for fuel and allowance costs. The model supplies a testable restriction for such a design: by Eq. \eqref{eq:5}, $-\mu'/v$ and $f'/[f(1-f)\mu]$ should be stable across unconstrained intervals where the ratios exist. The Maxwell relation, Eq. \eqref{eq:maxwell}, offers a second route. It equates the response of joint emissions to the CPS, which requires marginal emissions abroad, with the response of British taxable emissions to the allowance price, which requires domestic data only. The allowance price varied far more than the CPS, but it moved with fuel prices and its pass-through to import prices must be measured, so this route demands the same care as a direct test. Either design should also allow for anticipation, changes in exports and demand, and estimation error in marginal emissions abroad \cite{r18}.

\section{Conclusion}
Domestic fuel switching can offset the emissions associated with additional imports, but whether it does depends on which technologies operate together and which links can change their flows. Relative entropy makes this dependence explicit: the domestic response is governed by the variance of emission rates within each interval, and the threshold ratio of domestic to trade response scales follows from the joint distribution of taxable and physical emissions. Pooling across time inflates this variance, whereas pooling across technologies suppresses it, and fixing individual interconnectors yields sharp bounds on the threshold. The same structure implies that only the differential part of a carbon price can cause leakage and that a border adjustment removes it only if it charges marginal emissions. For Britain's Carbon Price Support at equal response scales, the full-period reduction survives every combination of link restrictions in Proposition 3 when gas is combined cycle, whereas treating all gas as open cycle reverses the sign.

Two qualifications point to future work. First, the annual results are conditional. In 2019 the combined-cycle threshold rises to 1.826, from 0.906 in 2018, as coal's share of fossil output falls to 4.93\% and the scope for domestic switching shrinks, so the sign depends on which links can adjust. This reversal reflects the mechanics of a system that is becoming too clean to switch, not evidence that decarbonization causes leakage. Second, monthly regressions yield unstable coefficients and cannot identify the response scales, which remain the central empirical unknown. Estimating them requires intervals with exogenous price variation, observed spare capacity and unit-level availability, together with a classification of gas plants by which technologies can substitute for each other at short notice; the Maxwell relation of Sec.~\ref{sec:potential} suggests the EU allowance price as one source of such variation. Until then, the evidence supports a comparison of operating states and leaves the causal effect of Britain's tax open.
\begin{acknowledgments} 
B.C. acknowledges financial support from the Agencia Nacional de Investigaci\'on y Desarrollo (ANID), Chile, through the National Doctoral Scholarship and the Complementary Benefits for Operational Expenses [Grant/Folio No.~21250015]. B.C. acknowledges support from PUCV and Dirección de Postgrado at UTFSM.
\end{acknowledgments} 
\section*{Data and code availability}
The data that support the findings of this article are openly available \cite{Zenodo}, embargo periods may apply. The deposit contains the packages \path{Carbon_Leakage_Data_v3.1.zip} and \path{Carbon_Leakage_Code_v3.1.zip}, with reduced inputs, source hashes, estimation code and all sensitivity tests. Supported by National Energy SO Open Data. Contains public sector information licensed under the Open Government Licence v3.0.

\section*{AI Use Disclosure}
All ideas, analyses, and results presented in this work are original and were developed by the authors. Generative AI tools were used only after the analysis and discussion had been written, and solely to improve the presentation of the manuscript. Specifically, the authors used ChatGPT Astra 6.3 (GPT-5.6; OpenAI) and Claude Opus 5.5 (Anthropic) to improve the grammar, clarity, cohesion, and style of the text, as the authors are not native English speakers; to improve the notation and presentation of the analytical expressions; and to improve the readability and documentation of the publicly released auxiliary numerical code. The authors critically reviewed and edited all AI-assisted output and independently verified all derivations and numerical procedures. The authors take full responsibility for the content and accuracy of the manuscript.

\end{document}